\documentclass[fleqn,usenatbib]{mnras}
\usepackage[toc,page]{appendix}

\usepackage{newtxtext,newtxmath,nicefrac}
\usepackage{comment}

\usepackage[T1]{fontenc}

\usepackage{longtable,pdflscape}

\DeclareRobustCommand{\VAN}[3]{#2}
\let\VANthebibliography\thebibliography
\def\thebibliography{\DeclareRobustCommand{\VAN}[3]{##3}\VANthebibliography}

\usepackage{graphicx}	
\usepackage{amsmath}	
\usepackage{orcidlink}

\title[Star-forming regions in the outer Galaxy]{On the identification of candidate intermediate-mass star-forming regions in the outer Galaxy}

\author[Larose et al.]{
Nicholas Larose$^{1}$\orcidlink{0000-0002-0828-7726},
C. R. Kerton$^{1}$\orcidlink{0000-0003-1539-3321}, 
Kathryn Devine$^{2}$\orcidlink{0000-0002-3723-6362},
Grace Wolf-Chase$^{3}$ \orcidlink{0000-0002-9896-331X}
\\
$^{1}$Iowa State University, Department of Physics and Astronomy, 2323 Osborn Dr. Ames, IA 50011, USA\\
$^{2}$The College of Idaho, 2112 Cleveland Blvd., Caldwell, ID 8II5, USA\\
$^{3}$Planetary Science Institute, 1700 East Fort Lowell, Suite 106, Tucson, AZ 85719 USA
}

\date{Accepted XXX. Received YYY; in original form ZZZ}

\pubyear{2026}

\begin{document}

\graphicspath{{./}{figures/}}

\label{firstpage}
\pagerange{\pageref{firstpage}--\pageref{lastpage}}
\maketitle

\begin{abstract}
Intermediate-mass star-forming regions share properties with both their low- and high-mass counterparts, including their surface densities, molecular outflow rates, and degree of stellar clustering. One way these regions have been identified is through their distinct infrared colours combined with a lack of radio continuum emission; however, this pair of observables is not unique, as it also occurs for young high-mass star-forming regions. Resolving this ambiguity generally requires high-resolution radio/submillimetre imaging or spectroscopic follow-up observations. In this paper, we identify an alternative method to resolve this ambiguity by investigating the large-scale ($\sim$10 pc) environments around sites of both candidate intermediate-mass and high-mass star-forming regions found in the outer Galaxy. We used \textit{Herschel} and \textit{Planck} data to create column density maps and probability distribution functions (N-PDFs). The N-PDF parameters $\eta_t$ and $A_V\text{(peak)}$ were shown to correlate with physical properties of their star-forming region environments including the total gas masses, dense gas masses, and star-formation rates. While many of the candidate intermediate-mass objects share environmental properties with their high-mass counterparts, a subset of these objects appear more analogous with low-mass star-formation sites; these represent regions that are less likely to form high-mass stars. The results of our study highlight the importance of the large-scale environment in controlling the onset of high-mass star formation. 

\end{abstract}

\begin{keywords}
stars: formation - stars: protostars
\end{keywords}


\section{Introduction}\label{sec:Introduction}

High-mass star-forming regions are associated with more extreme environments than those where low-mass stars form. These regions generally have larger volume and surface densities, outflows, accretion rates, and primarily form in clustered environments \citep{Beuther2025}. These trends are identified through comparisons of star-forming regions that exhibit tracers of high-mass star formation (such as radio emission from \ion{H}{II} regions, dense gas tracers such as HCN or NH$_3$, or maser emission in the early stage of star formation) against those which do not. 

Recently, \citet{Devine2026} published photometric and physical data on a large collection of Galactic star-forming regions in the Mid-InfraRed Interstellar Objects and Nebulae (MIRION) catalogue. This heterogeneous mixture of objects has been shown (through a combination of catalogue cross-matching and infrared colour analysis, \citealt{Kerton2015}) to consist mostly of compact, clump-scale (0.2--3~pc, \citealt{Bergin2007}) photodissociation regions (PDRs) associated with intermediate- and high-mass star-forming regions. Interestingly, approximately 77 per cent of the MIRION sources either have no catalogued association with high-mass star-formation tracers or have a classification of \textit{WISE} Quiet (Q), where there is no detectable radio emission. The nature of these objects is ambiguous as they could be high-mass star-forming regions in very early stages of their evolution, or more evolved intermediate-mass star-forming regions, as both types of objects are expected to be infrared bright and radio quiet. Direct determination of the spectral type of the central photoionizing source(s) would unambiguously reveal the nature of these objects, but this is extremely challenging observationally due to the large distances and high levels of extinction typically associated with the regions.

When considering multi-scale accretion mechanisms for star formation, modelling and simulations have found that gas mass and surface densities increase as a function of evolutionary stage (e.g. \citealt{Lee2016,Ibanez2017,Gonzalez2020,Camacho2020}). These models have shown that while the early stages of star/cluster formation can be similar to one another, the total material to ever enter the star-forming region (or equivalently the total mass involved in the history of the star-forming region, \citealt{Semadini2018,Larose2026}) is the most important feature in identifying their final evolutionary state. However, this quantity may not be directly obtainable, as this would require knowledge of the total gas inflow/outflow history. Thus, other properties of the surrounding star-formation environment tied to this value, such as the instantaneous reservoir mass may be useful.

Regions with small mass reservoirs coincident with a detectable PDR could imply the object is more likely an intermediate-mass star-forming region as opposed to an earlier stage, high-mass one. Models from \citet{Diaz1998} demonstrating PDR and \ion{H}{II} region expansion in molecular clouds of both constant and increasing density concluded that stars between 3 and 5 M$_\odot$ represent the lower limit for stars able to produce PDRs. The resulting PDRs from these lower-mass stars, while much less destructive than their O-type counterparts, still has the potential to hinder the formation of high-mass stars. Additionally, work from \citet{Hernandez2024} and \citet{Aladarondo2025} suggests that intermediate-mass PDRs can have effects on the local environment, with dissociating fluxes leading to considerable molecular destruction that limits star formation, albeit to a lesser extent than from \ion{H}{II} regions.

Many recent studies have investigated environmental properties of different star-forming regions, ranging from quiescent to low, intermediate, and high-mass. For instance, \citet[][S22 hereafter]{Schneider2022} found that the column density probability distribution function (N-PDF) exhibits different properties depending on the type of star formation occurring. Additionally, the Kennicutt-Schmidt law (\citealt{Schmidt1959, Kennicutt1998, Kennicutt2012}), which relates the gas surface density to the star-formation rate (SFR) has been shown to differ for nearby low-mass and distant high-mass star-forming regions \citep{Jiao2025}. This has not only been seen in Galactic star-forming regions, but also in extragalactic systems \citep{Gao2004}. These metrics may present potential paths forward for differentiating candidate intermediate-mass and high-mass star-forming regions based on their environmental properties.

In this paper, the environments around candidate intermediate-mass star-forming regions will be explored, including an analysis of their N-PDFs, dense gas masses and SFRs. Questions to be addressed in this work include: Can N-PDFs and other environmental properties be used to differentiate intermediate- and high-mass star-forming regions at early stages of their evolution? Do regions hosting PDRs without signs of high-mass star formation exhibit different environmental properties than those coincident with signatures of high-mass star formation? 

Section~\ref{sec:Data} outlines the data used in this analysis. Section~\ref{sec:Methodology} reviews the current understanding of N-PDFs, details the construction of the N-PDFs for this work, and describes how SFRs are obtained. The results of this work are explained in Section~\ref{sec:Results}. Our conclusions are presented in Section~\ref{sec:Conclusion}.

\section{Data}\label{sec:Data}

High-mass and candidate intermediate-mass star-forming regions were identified using the MIRION catalogue \citep{Devine2026}. This catalogue was constructed using infrared data from the \textit{Spitzer}, \textit{Herschel} and \textit{WISE} missions. In addition to providing photometry, distances, and physical properties (e.g. mass, radius, and luminosity), this catalogue includes categorical classifications for approximately 6200 infrared sources based on catalogue crossmatches with various star-forming region catalogues. The MIRION source distances were obtained by using $^{13}$CO derived local standard of rest velocities as inputs for the Parallax-Based Distance Calculator V2 from \citet{Reid2019} (see \citealt{Devine2026} for details of the distance determination and catalogue crossmatching procedures).

For this study, MIRION sources having unique catalogue crossmatch classifications indicative of high-mass star formation (e.g. Candidate-\ion{H}{II} Region, Known-\ion{H}{II} Region, UC\ion{H}{II} region) were labelled as high-mass regions. Sources with ambiguous classifications, e.g. UC\ion{H}{II} region in one catalogue, but Planetary Nebula in another, were omitted.

Our candidate intermediate-mass region sample was initially selected from MIRION objects either having only a \textit{Herschel} Hi-GAL clump association (Hi-GAL Only sources hereafter) or having a unique \textit{WISE} Quiet (Q) classification. Some of the \textit{WISE} Q sources were reclassified in our study as high-mass regions if they were listed as having detectable radio emission from the \citet{Armentrout2021} 9 GHz radio continuum follow-up study of \textit{WISE} Q objects.

Our study examines the region covered by the \textit{Spitzer} Mapping of the Outer Galaxy (SMOG) survey \citep{Carey2008}. This survey covers a roughly 30 deg$^2$ field in the Galactic plane ($\ell\approx$\ 100--110$^\circ$, $b\approx$\ 0--3$^\circ$), housing prominent \ion{H}{II} regions such as Sharpless 135 and Sharpless 146. This region was selected for three reasons. First, in addition to being covered by the MIRION catalogue, there is a young stellar object (YSO) catalogue \citep{Winston2019} that can be used for star-formation rate calculations. Second, there are \textit{Herschel} PACS and SPIRE images that enable the creation of column density maps to study the environment surrounding MIRION objects. Finally, its outer Galaxy location simplifies some aspects of the analysis. Specifically, this allows for more accurate distance determination as there is no near-far kinematic distance ambiguity, and Galactic structure in this direction is relatively simple; the majority of the MIRION sources are located in either the Local or Perseus Arms, with only a few in the Outer Arm (see \citealt{Devine2026} for details on the distance determination technique). In addition, the limited amount of foreground and background material, compared with a typical line of sight towards the inner Galaxy, reduces confusion and allows for improved confidence in isolating gas and dust structures associated with particular star-forming regions. 

Limiting the search of the MIRION catalogue to the SMOG area resulted in an initial sample of 55 candidate intermediate-mass star-forming regions. Of these, 4 were classified as \textit{WISE} Q and 51 as Hi-GAL Only. The initial sample of 18 high-mass star-forming regions was divided between 7 reclassified \textit{WISE} Q, 4 Red Midcourse Space Experiment (RMS) \ion{H}{II} regions, 8 \textit{WISE} Candidate (C), and one as both RMS \ion{H}{II} and \textit{WISE} C.

\begin{figure*}
    \centering
    \includegraphics[width=1.0\linewidth, alt={False-colour image of the dust component of the SMOG region, with the x-axis in units of Galactic longitude, and the y-axis in units of Galactic latitude, with shorter wavelengths mapped to blue and longer wavelengths mapped to red. The brighter blue regions indicate active star-formation, with filamentary structure abundant throughout the field.}]{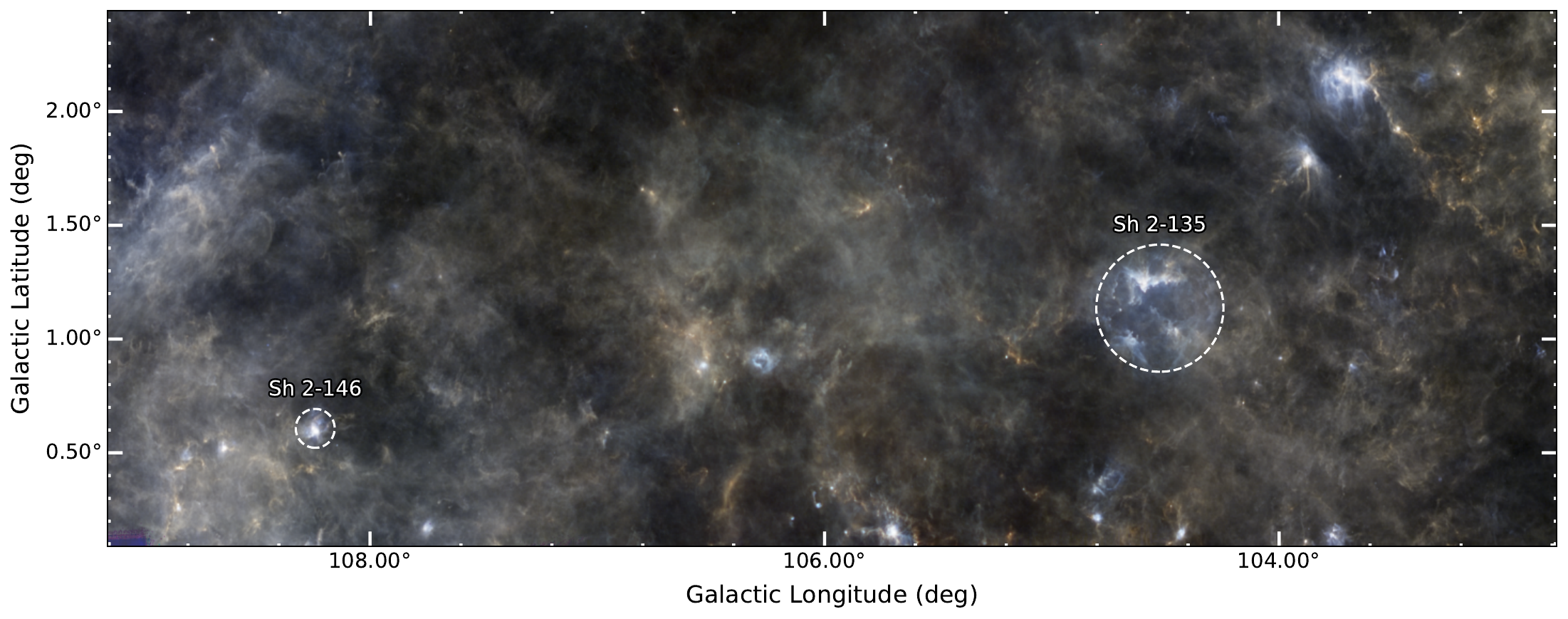}
    \caption{False-colour image of the SMOG region, with red, green and blue mapped to \textit{Herschel} SPIRE 350, 250, and 160 $\mu$m respectively. Prominent, well-known sources located in the SMOG region are indicated with dashed lines.}
    \label{fig:SMOG_3colour}
\end{figure*}

Our column density maps were generated from \textit{Herschel} mosaics of the SMOG region from PACS at 160 $\mu$m (13.1 arcsec beamsize), and from SPIRE at 250, 350, and 500 $\mu$m (18.1, 24.9, and 36.3 arcsec beamsize respectively \citealt{Ibar2010, SPIREHandbook2014}). The PACS 160 $\mu$m mosaic was obtained directly from the \textit{Herschel} PACS Highly Processed Data Products (PHPDP; \citealt{PHPDP2020}) site at the NASA/IPAC Infrared Science Archive (IRSA). Similar highly processed mosaics of the SMOG region for SPIRE did not exist, so the three SPIRE mosaics were created using the \textsc{astropy} \textsc{reproject} mosaicking package \citep{Robitaille2024} to combine a series of roughly 3$^\circ\times$3$^\circ$ cutouts of \textit{Herschel} High Level Images obtained from the \textit{Herschel} Science Archive (\citealt{Eiroa2013, HSAHLI_2020}). Brightness offsets for all mosaics, which are necessary because the \textit{Herschel} images are not absolutely calibrated, were estimated using data products from \textit{Planck} \citep{Planck2014} (see Section~\ref{sec:Methodology} for details). 

\section{Methods}\label{sec:Methodology}

\subsection{Column Density Maps}\label{sec:columndensitymaps}

Column density maps for the entire Galactic plane created by \citet{Marsh2017} are available; however, as noted by S22, these maps make use of the 70 $\mu$m PACS band which traces hot dust from cloud surfaces as opposed to the cool, bulk atomic and molecular gas. For consistent comparison of N-PDF properties with S22, we generated our own high-resolution maps using the publicly available \textsc{getsf} software package \citep{Menshchikov2021}.

Column density maps of the SMOG region were generated using the \textsc{GETSF} utility \textsc{hires}, which uses pixel-by-pixel greybody fitting of \textit{Herschel} images at 160, 250, 350, and 500 $\mu$m to derive dust temperature and column density maps.

Dust spectral properties were modelled using an opacity $\kappa_0 = 9.31$~cm$^2$ g$^{-1}$ at reference wavelength $\lambda_0$=300 $\mu$m, and a spectral emissivity index $\beta$=2. For information on how different values of the reference opacity and spectral emissivity index affect the derived column density maps, see \citet{Zielinski2024}. 

Input \textit{Herschel} mosaics were first reprojected to a common pixel grid (in our case we arbitrarily chose the 6 arcsec pixel grid of the 250~$\mu$m mosaic). Masks were then created so that the final column density maps were constructed only for areas having full coverage in all PACS and SPIRE bands, as there is a slight offset in spatial coverage for the two instruments. We chose to remove from our study MIRION sources in the SMOG region not having both PACS and SPIRE coverage, so our final sample consists of 42 candidate intermediate-mass star-forming regions (2 \textit{WISE} Q, 40 Hi-GAL Only), and 13 high-mass star-forming regions (6 reclassified \textit{WISE} Q, 3 RMS \ion{H}{II} regions, and 4 \textit{WISE} C). 

After reprojection, we followed the procedure outlined in detail by \citet{Lombardi2014} to create mosaics having an absolute brightness calibration. In brief, absolutely-calibrated \textit{Planck} maps were used to determine the expected flux densities from \textit{Herschel} at the appropriate PACS and SPIRE passbands. To do this, the \textit{Herschel} images were first degraded to a common 5 arcmin resolution matching that of the \textit{Planck} optical depth and effective dust temperature maps. Then a linear fit was made comparing the expected \textit{Herschel} fluxes calculated from the \textit{Planck} maps ($S_\text{Planck}$) to observed fluxes taken directly from the \textit{Herschel} maps ($ S_\text{Herschel}$),
\begin{equation} \label{eqn:offset}
    S(\nu)_\text{Herschel} = a_\nu+b_\nu S(\nu)_\text{Planck} .
\end{equation}
The $a_\nu$ values are input to \textsc{getsf} to provide the required absolute photometric calibration. The quality of the offset values is examined by \textsc{getsf} by comparing the median dust temperature values calculated using different passband pairs (e.g. the median temperature derived from 160-250 $\mu$m and 250-350 $\mu$m images). If the relative difference of the two medians is less than 5 percent, the offset values are accepted. We determined offset values of 115.8, 95.9, 55.9, and 24.6 MJy sr$^{-1}$ for the 160, 250, 350 and 500 $\mu$m mosaics respectively. 

\begin{figure*}
    \centering
    \includegraphics[width=1.0\linewidth, alt={Log-scaled black and white image of the column density of the SMOG region, with denser regions indicated as white. The x-axis is the Galactic longitude, while the y-axis is the Galactic latitude. Blue circles indicate the locations of candidate intermediate-mass MIRION sources. Red circles indicate the locations of high-mass MIRION sources.}]{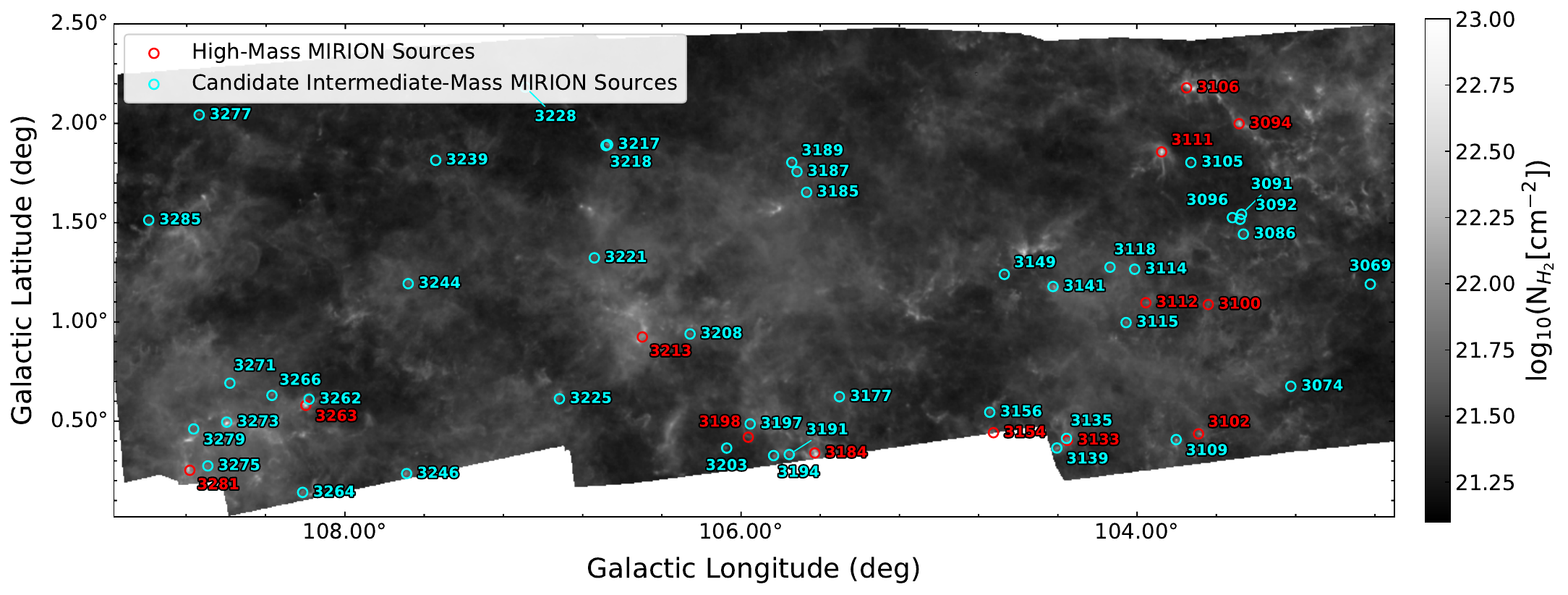}
    \caption{Column density map of the SMOG region. The colour-bar indicates the logarithm of the column density. Overlaid on the plot are the candidate intermediate-mass MIRION sources (cyan) and the high-mass sources (red) with their associated MIRION identification number. See text for details.}
    \label{fig:SMOG_CDM_wMIRION}
\end{figure*}

With appropriate zero-level offset values, \textit{hires} is able to create column density maps at the resolution of the various input images, in our case ranging from 13.5 arcsec to 36.3 arcsec.  \citet{Menshchikov2021} cautions that high-resolution column density maps can be susceptible to the amplification of artifacts in input images resulting in small-scale distortions. In our case we think this is not a significant issue given the high quality of the input PACS maps. They also caution against over-interpreting density profiles derived for very dense protostellar structures from these maps, but that is not a focus of this study. With those points in mind, for our analysis we adopted the highest resolution column density map, which is shown in  Fig.~\ref{fig:SMOG_CDM_wMIRION}. 

\subsection{N-PDF Background}\label{sec:NPDFs}

As discussed in Section~\ref{sec:Introduction}, N-PDFs can be obtained to derive properties of the environments surrounding our MIRION sources. In this section we provide a brief summary of the properties of N-PDFs and their interpretation. A detailed discussion can be found in \citet{Chen2018} and S22.

N-PDFs associated with star-forming regions generally have a two-part structure consisting of a log-normal section, tracing the low column density diffuse interstellar medium (ISM), and a power-law section, tracing higher column density structures such as dense filaments, clumps, and cores. The log-normal form of the low column density part of the N-PDF is the natural result of a hierarchical/turbulent density field created through shocks. The width of this portion reflects the degree of turbulence present in the region, quantified for example by the sonic Mach number, and typically has a logarithmic width between 0.2 and 0.5 \citep{Ossenkopf2016}. 

The power-law tails of the N-PDF are thought to arise from the sum of individual self-gravitating sub-structures. Under self-gravity, the tails begin at low-column densities, gradually flattening and extending to higher densities over time \citep{Girichidis2014}. These tails generally have slopes between 1 and 4, where values between 2 and 3 are expected for objects undergoing free-fall gravitational collapse \citep{Ossenkopf2016}.

In practice, N-PDFs of star-formation sites are often fit using permutations of this basic structure including single log-normals, multiple log-normals, and multiple log-normals together with single or multiple power-law tails \citep{Schneider2022}.

It should be noted that there is no universally agreed upon picture of the physical processes underpinning observed N-PDF structure. As discussed in detail in S22, structures in the N-PDF are thought to be related to important physical thresholds/processes related to star-formation activity. For example, the transition point between the log-normal and power-law portions of the N-PDF (commonly referred to as a deviation point) could reflect a change in the dominant physical process controlling ISM structure (turbulence versus self-gravitation). 

The idea that there exists a column density threshold reflecting stark changes star-formation activity (commonly adopted at $A_V=8$) has been around for over a decade (e.g. \citealt{Lada2010,Evans2014,Konyves2015}). Conversely, other studies of nearby clouds and cores (e.g. \citealt{Benedettini2018, Pokhrel2020, Schneider2022}) identified a variety of different thresholds as low as $A_V=2$, suggesting that star-formation thresholds may depend on local cloud properties such as evolutionary stage, magnetic fields, non-thermal velocity dispersions, and local radiation fields. Perhaps not surprisingly, analytic calculations, observations and simulations all show that N-PDFs are expected to change shape as a star-forming region evolves and ISM structures form and disperse (\citealt{Kainulainen2009, Ballesteros2011, Kortgen2017, Jaupart2020, Appel2022}).

The shape of the N-PDF is particularly affected by completeness and confusion issues related to the size of the region being analysed and from background/foreground subtraction. \citet{Lombardi2015} suggested that the N-PDF is complete down to the column density traced by the lowest closed contour in a column density map (see also \citealt{Chen2018}). \citet{Kortgen2019}, using N-PDFs of simulated star-forming regions, showed that this last closed contour shifts towards lower column densities with increasing field-of-view, and sufficiently large fields contain a last closed contour which captures the log-normal portion of the N-PDF. In practice obtaining a sufficiently large field of view can be challenging as increasing the field-of-view makes it more likely to include material associated with other star-forming regions. 

\citet{Schneider2015} analysed the effect of line-of-sight contamination from foreground and background clouds on N-PDFs. Using simulations, they demonstrated that constant level background subtraction restores the expected, uncontaminated, N-PDF shapes. In general, (constant) background subtraction of observed N-PDFs broadens the overall distribution, shifts the peak to lower column densities, and flattens the power-law slope.

\subsection{Application of N-PDFs to Star-Forming Regions} \label{sec:NPDF_Appli}

Recently, S22 looked at 29 different Galactic star-forming regions with varying amounts of star formation activity, classifying them as quiescent, low, intermediate or high-mass based off of the types of stars forming and their total gas mass. After correcting for line-of-sight contamination through subtraction of a constant background extinction (estimated from regions with little emission), they constructed N-PDFs for all 29 regions. They found that a majority of their background-subtracted N-PDFs were well fit by models constructed with an error slope, two log-normals and two power-law tails (ELL2P). Using a $\Delta$-variance technique (see S22 for details) and analysing their N-PDF parameters, they found positive correlations between the total gas mass and the transitional column densities ($\eta_{t,1}, \eta_{t,2}$), as well as correlations between the total gas mass and peak column densities (hereafter $A_V \text{(peak 1)}$ and $A_V \text{(peak 2)}$). They state that the characteristic parameters of the N-PDF depend on environmental properties, allowing for distinctions to be made between different cloud types. 

Additionally, \citet{Jiao2025} recently analysed N-PDFs (fit by a single log-normal plus a power-law) for different star-forming regions, separated by distant high-mass regions and nearby ``lower-mass'' regions. They found that the dense gas mass above $\eta_t$ was a good representation of the $A_V>8$ threshold for dense gas, and that there was clear separation between the nearby ``lower-mass'' and distant ``high-mass'' samples on the SFR versus dense-gas mass diagram. These works demonstrate that the N-PDFs of environments hosting different sites of star formation vary, and may be used to differentiate regions of intermediate- and high-mass star formation.  

\subsection{N-PDF Construction}\label{sec:NPDF_Const}

\begin{figure}
    \centering
    \includegraphics[width=1.0\linewidth, alt={Zoomed in column density map of an individual MIRION source. The x-axis is the Galactic longitude, while the y-axis is the Galactic latitude. The column density map is log-scaled with brighter regions indicating higher column density. Lines of constant logarithmic column density are throughout the image. The location of the central high-mass MIRION source is in the middle of the image, indicated by a red cross. A nearby candidate intermediate-mass MIRION source is off to the right, indicated by a blue cross. The background region selected for correction is shown as a white dashed box.}]{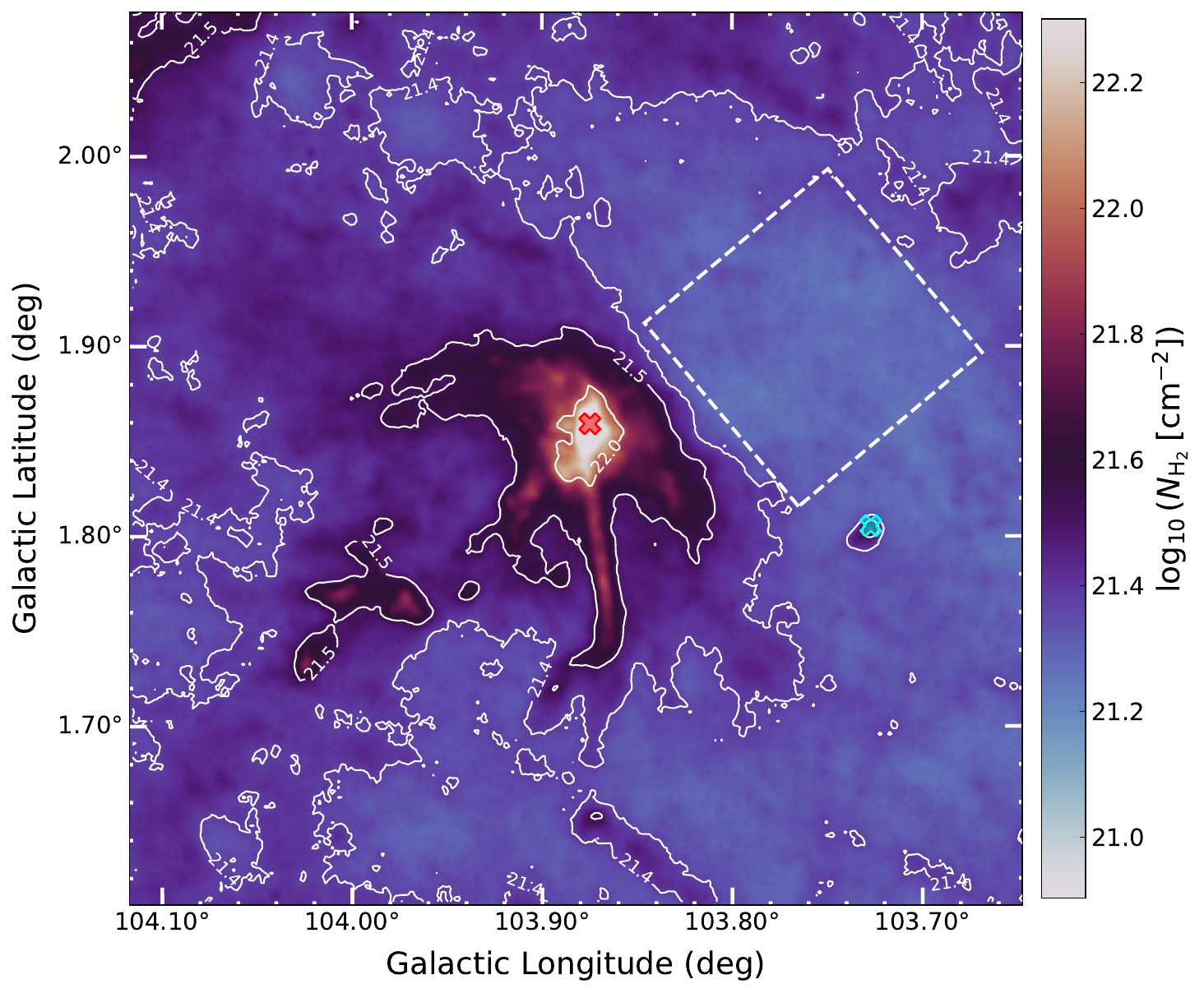}
    \caption{100 pc$^2$ column density map cutout. The manually selected region for background estimation is shown as the white dashed box. The mean N(H$_2$) of this region is 1.91$\times$10$^{21}$ cm$^{-2}$. Contours of constant log$_{10}$(N$_\text{H$_2$}$) are shown at  21.38, 21.53, and 21.98 cm$^{-2}$. The central red cross corresponds to the location of the high-mass MIRION object 3111, classified as a both a \textit{WISE} C and a MSX6C YSO. The blue cross corresponds to the intermediate-mass MIRION object 3105, classified as Hi-GAL Only.}
    \label{fig:columndensitywbkgcutout}
\end{figure}

\begin{figure}
    \centering
    \includegraphics[width=1.0\linewidth, alt={Column density probability functions plotted against eta, the natural logarithm of column density divided by the mean column density. The red column density probability function is background subtracted, while the black column density probability function is before background subtraction, shifted to the right and more narrow relative to the red distribution. A black dashed vertical line indicates the pre-correction last closed contour, lying near the transitional column density post-correction.}]{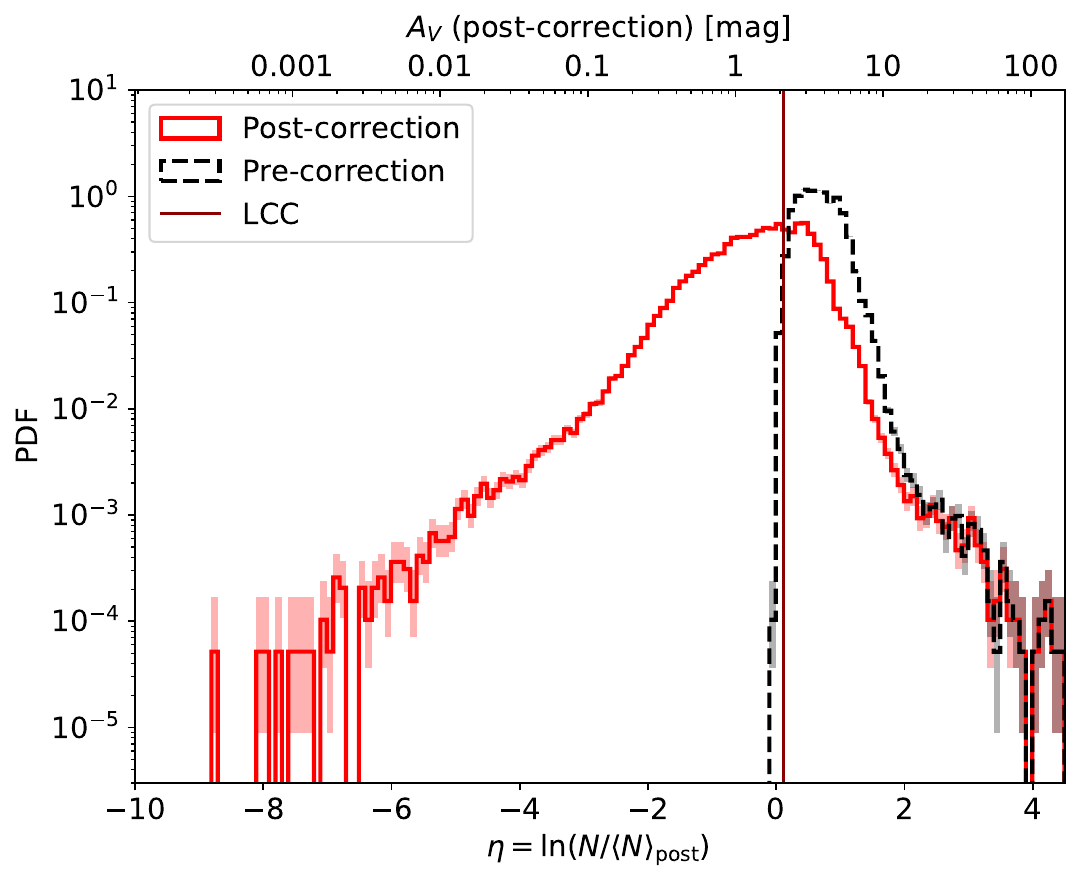}
    \caption{Original N-PDF (black) overlaid on corrected N-PDF (red) with the dark red vertical line indicating the location of the last-closed contour post-correction. The red and black shaded areas indicate the Poisson errors of the N-PDFs.}
    \label{fig:corrected_CDM_placeholder}
\end{figure}

The size of the region being used for N-PDF construction requires careful consideration. A large area will help ensure the N-PDF is well sampled in both the log-normal and power-law sections, but it could lead to the inclusion of unrelated emission near the cutout boundaries. Conversely, using too small an area would result in an N-PDF being complete only in the power-law portion of the N-PDF, leading to an overestimation of both $\eta_t$ and $A_V$ values. We found that a $10\times10$~pc area worked well for the MIRION sources in the SMOG region. This choice maximized the number of sources with complete N-PDFs while simultaneously minimizing the number of sources containing potentially unrelated emission. As seen in Fig.~\ref{fig:columndensitywbkgcutout}, a constant background value (the average of a visually selected low column density region), was subtracted from each column density map cutout before the N-PDF was calculated. A pre- and post-background subtracted N-PDF is shown in Fig.~\ref{fig:corrected_CDM_placeholder}, and the background corrections used are listed in Tables~\ref{tab:BackgroundNH2_IM} and \ref{tab:BackgroundNH2_HM}. By subtracting the mean background density, the N-PDF shifts to lower values of $\eta$ (calculated post-correction), broadening the entire N-PDF and flattening the slope of the power-law tail between $0\lesssim \eta \lesssim 2$.

\begin{table*}[!p]
\centering
\footnotesize
\setlength{\tabcolsep}{3pt}
\renewcommand{\arraystretch}{0.9}
\caption{Best fit models for candidate intermediate-mass and high-mass star-forming regions. $A_V$ (peak~1) and $A_V$ (peak~2) are the log-normal peaks in magnitudes, $\sigma_{\eta_1}$ and $\sigma_{\eta_2}$ are the widths of the first and second log-normal components, $\eta_{t,1}$ and $\eta_{t,2}$ are the first and second deviation points also in magnitudes. Slope~1 and Slope~2 are the first and second power-law tail slopes. $^{\dagger}$ marks indicate that source has significant unrelated emission. $^{\ast}$ and $^{\diamond}$ mark candidate intermediate-mass sources with a post-correction total gas mass below (CIM$_{\rm low}$) and above (CIM$_{\rm high}$) $\sim$500~M$_{\odot}$, respectively. $^{**}$ indicates sources with negligible gas mass post-background correction. Mean values are quoted with their standard deviations.}
\label{tab:BIC_model_results}
\begin{tabular}{lccccccccc}
\hline\hline
Region & Best Fit Model & $A_V$ (peak 1) & $A_V$ (peak 2) & $\sigma_{\eta_1}$ & $\sigma_{\eta_2}$ & $\eta_{t,1}$ & $\eta_{t,2}$ & Slope 1 & Slope 2 \\
\hline
\multicolumn{10}{l}{\textit{High-Mass Sources}} \\
\hline
3094 & ELL2P & 0.31 & 0.94 & 0.62 & 0.56 & 2.10 & 6.09 & $-1.27$ & $-2.24$ \\
3100 & ELL2P & 0.17 & 0.66 & 0.33 & 0.76 & 1.27 & 1.67 & $-3.20$ & $-5.23$ \\
3102 & ELL2P & 0.23 & 0.82 & 0.91 & 0.50 & 2.15 & 5.35 & $-0.51$ & $-2.88$ \\
3106 & ELL2P & 0.64 & 1.41 & 0.57 & 0.19 & 1.77 & 5.34 & $-1.25$ & $-1.76$ \\
3111 & ELL2P & 0.61 & 0.87 & 0.47 & 0.08 & 1.39 & 1.53 & $-0.17$ & $-1.74$ \\
3112 & ELLP & 0.66 & 1.48 & 0.39 & 0.13 & 1.59 & -- & $-3.82$ & -- \\
3133 & ELL2P & 1.08 & 1.10 & 1.84 & 0.44 & 3.75 & 6.46 & $-4.96$ & $-2.09$ \\
3154 & ELLP & 0.45 & 0.57 & 0.22 & 1.54 & 4.75 & -- & $-4.84$ & -- \\
3184 & ELL2P & 0.57 & 1.58 & 0.31 & 0.36 & 2.24 & 5.08 & $-0.37$ & $-1.62$ \\
3198 & ELL2P & 0.47 & 1.24 & 0.16 & 1.63 & 1.38 & 3.96 & $-1.12$ & $-5.70$ \\
3213 & ELL2P & 1.17 & 2.48 & 0.10 & 1.68 & 2.59 & 7.41 & $-2.31$ & $-4.60$ \\
3263 & ELL2P & 1.76 & 1.94 & 0.30 & 1.46 & 2.05 & 5.76 & $-2.12$ & $-0.86$ \\
3281 & ELL2P & 0.64 & 1.71 & 0.19 & 0.48 & 2.84 & 3.61 & $-0.36$ & $-2.34$ \\
\hline
Mean &  & 0.67 $\pm$ 0.44 & 1.29 $\pm$ 0.55 & 0.49 $\pm$ 0.46 & 0.76 $\pm$ 0.60 & 2.30 $\pm$ 1.01 & 4.75 $\pm$ 1.88 & $-2.02$ $\pm$ 1.69 & $-2.82$ $\pm$ 1.61\\
Median &  & 0.61 & 1.24 & 0.33 & 0.50 & 2.10 & 5.34 & $-1.27$ & $-2.24$ \\
\hline
\multicolumn{10}{l}{\textit{Candidate Intermediate-Mass Sources}} \\
\hline
3069$^{\ast}$ & ELL2P & 0.21 & 0.57 & 0.60 & 0.41 & 0.77 & 1.24 & $-5.94$ & $-1.14$ \\
3074$^{\diamond}$ & ELLP & 0.88 & 1.37 & 0.37 & 0.33 & 5.25 & -- & $-3.21$ & -- \\
3086$^{\ast}$ & ELP & 0.26 & -- & 1.26 & -- & 1.01 & -- & $-4.76$ & -- \\
3091$^{\ast}$ & ELP & 0.36 & -- & 0.40 & -- & 0.68 & -- & $-3.87$ & -- \\
3092$^{\ast}$ & ELP & 0.53 & -- & 0.38 & -- & 0.90 & -- & $-5.76$ & -- \\
3096$^{\ast}$ & ELP & 0.45 & -- & 0.78 & -- & 0.85 & -- & $-5.84$ & -- \\
3105$^{\ast}$ & LL2P & 0.07 & 0.36 & 1.60 & 0.82 & 0.37 & 0.75 & $-4.47$ & $-1.26$ \\
3109$^{\diamond}$ & ELLP & 0.62 & 1.80 & 0.51 & 0.91 & 11.81 & -- & $-1.73$ & -- \\
3114$^{\diamond}$ & ELLP & 0.35 & 1.50 & 0.42 & 0.65 & 1.58 & -- & $-5.98$ & -- \\
3115$^{\ast}$ & ELP & 0.60 & -- & 0.25 & -- & 0.83 & -- & $-2.29$ & -- \\
3118$^{\diamond}$ & ELLP & 0.45 & 1.09 & 0.38 & 0.27 & 1.29 & -- & $-5.42$ & -- \\
3135$^{\diamond}$ & ELL2P & 1.10 & 1.13 & 1.88 & 0.52 & 3.85 & 6.29 & $-5.33$ & $-1.50$ \\
3139$^{\diamond}$ & ELLP & 0.31 & 1.62 & 0.48 & 0.75 & 3.77 & -- & $-3.87$ & -- \\
3141$^{\diamond}$ & ELL2P & 0.24 & 1.23 & 0.58 & 0.52 & 2.16 & 4.86 & $-3.69$ & $-1.16$ \\
3149$^{\dagger,\diamond}$ & ELL2P & 0.78 & 1.27 & 0.48 & 0.11 & 1.82 & 6.27 & $-1.33$ & $-2.13$ \\
3156$^{\diamond}$ & ELP & 0.24 & -- & 1.62 & -- & 2.83 & -- & $-3.18$ & -- \\
3177$^{\dagger,\diamond}$ & ELL2P & 0.82 & 1.03 & 0.10 & 0.68 & 1.46 & 1.77 & $-4.41$ & $-2.57$ \\
3185$^{\diamond}$ & ELL2P & 0.62 & 0.77 & 0.19 & 0.91 & 1.65 & 3.44 & $-5.81$ & $-3.21$ \\
3187$^{\ast}$ & ELLP & 0.64 & 0.76 & 0.12 & 1.28 & 0.80 & -- & $-2.97$ & -- \\
3189$^{\ast}$ & ELP & 0.35 & -- & 0.70 & -- & 2.24 & -- & $-1.46$ & -- \\
3191$^{\diamond}$ & ELLP & 1.17 & 2.37 & 0.23 & 1.80 & 2.78 & -- & $-3.00$ & -- \\
3194$^{\diamond}$ & ELL2P & 0.45 & 1.35 & 0.52 & 0.21 & 1.93 & 3.22 & $-0.31$ & $-5.82$ \\
3197$^{\diamond}$ & ELLP & 1.42 & 1.45 & 1.05 & 0.22 & 3.58 & -- & $-5.81$ & -- \\
3203$^{\ast}$ & EL2P & 0.41 & -- & 0.86 & -- & 0.44 & 2.41 & $-2.25$ & $-4.84$ \\
3208$^{\diamond}$ & EL2P & 1.12 & -- & 0.37 & -- & 1.55 & 2.54 & $-0.58$ & $-5.34$ \\
3217$^{\diamond}$ & ELLP & 0.45 & 1.10 & 0.70 & 0.10 & 2.32 & -- & $-1.78$ & -- \\
3218$^{\diamond}$ & ELL2P & 0.54 & 0.56 & 1.92 & 0.07 & 1.19 & 1.54 & $-5.76$ & $-2.04$ \\
3221$^{\dagger,\diamond}$ & ELL2P & 0.53 & 1.61 & 0.36 & 0.55 & 2.33 & 8.56 & $-2.44$ & $-4.67$ \\
3225$^{\ast}$ & ELLP & 0.25 & 0.55 & 1.31 & 0.31 & 2.04 & -- & $-3.18$ & -- \\
3228$^{**}$ & EL2P & 0.36 & -- & 1.12 & -- & 0.70 & 1.04 & $-1.81$ & $-5.99$ \\
3239$^{\ast}$ & ELLP & 0.50 & 0.83 & 0.81 & 0.13 & 1.00 & -- & $-6.00$ & -- \\
3244$^{\diamond}$ & ELL2P & 0.69 & 0.77 & 0.11 & 0.61 & 1.60 & 2.63 & $-5.98$ & $-3.02$ \\
3246$^{**}$ & ELL2P & 0.39 & 0.72 & 0.19 & 0.32 & 1.33 & 2.02 & $-0.16$ & $-2.11$ \\
3262$^{\diamond}$ & ELLP & 0.51 & 2.18 & 1.14 & 0.24 & 7.66 & -- & $-0.86$ & -- \\
3264$^{**}$ & ELL2P & 1.13 & 1.19 & 0.06 & 1.08 & 1.24 & 3.88 & $-1.97$ & $-3.17$ \\
3266$^{\dagger,\diamond}$ & ELL2P & 2.13 & 2.59 & 1.14 & 0.05 & 3.16 & 13.68 & $-3.76$ & $-1.30$ \\
3271$^{\diamond}$ & ELL2P & 0.72 & 0.76 & 0.71 & 0.17 & 1.02 & 1.51 & $-0.02$ & $-5.96$ \\
3273$^{\diamond}$ & ELL2P & 0.56 & 2.07 & 0.62 & 0.44 & 2.43 & 3.73 & $-4.41$ & $-1.84$ \\
3275$^{\dagger,\diamond}$ & ELL2P & 0.87 & 1.32 & 0.09 & 0.38 & 2.13 & 3.28 & $-1.13$ & $-2.29$ \\
3277$^{\ast}$ & LLP & 0.14 & 0.30 & 1.35 & 0.60 & 2.77 & -- & $-1.05$ & -- \\
3279$^{\dagger,\diamond}$ & ELL2P & 2.19 & 2.64 & 0.07 & 0.27 & 3.46 & 5.28 & $-2.73$ & $-1.60$ \\
3285$^{\diamond}$ & ELL2P & 0.63 & 2.08 & 0.59 & 0.50 & 2.57 & 6.29 & $-3.65$ & $-5.16$ \\
\hline
Mean &  & 0.64 $\pm$ 0.46 & 1.28 $\pm$ 0.64 & 0.68 $\pm$ 0.50 & 0.51 $\pm$ 0.39 & 2.27 $\pm$ 2.05 & 3.92 $\pm$ 3.00 & $-3.33$ $\pm$ 1.90 & $-3.10$ $\pm$ 1.74\\
Median &  & 0.53 & 1.21 & 0.55 & 0.42 & 1.74 & 3.25 & $-3.20$ & $-2.43$ \\
\hline
\end{tabular}
\end{table*}

As shown in S22, different star-forming regions have been shown to be best fit by various combinations of error slopes (E), one or two log-normals (L, LL) and one or two power-law tails (P, PP). The authors fit their star-forming region N-PDFs with eight different models: ELP, ELLP, EL2P, ELL2P, LP, LLP, L2P and LL2P, identifying the best-fitting model using the minimum Bayesian Information Criterion (BIC) (see S22 for details). For consistent comparison, we adopted this methodology to identify the best-fitting model for all of the star-forming regions in our sample. The log-normal components of the fit have the general form
\begin{equation}
    \frac{M}{(2\pi\sigma^2_\eta)^{1/2}}e^{-(\eta-\mu)^2/(2\sigma_\eta^2)},
\end{equation}
while the power-law portions have the form 
\begin{equation}
    Mp_0e^{-\alpha\eta},
\end{equation}
where $\sigma$ is dispersion, $\eta$ is defined as $\ln\frac{\text{N}_\text{H$_2$}}{<\text{N}_\text{H$_2$}>}$, $\mu$ is the mean logarithmic column density, $p_0$ is the amplitude of the N-PDF at $\eta_t$, and $M$ is the normalization parameter. 

\begin{figure}
    \centering    \includegraphics[width=1.0\linewidth]{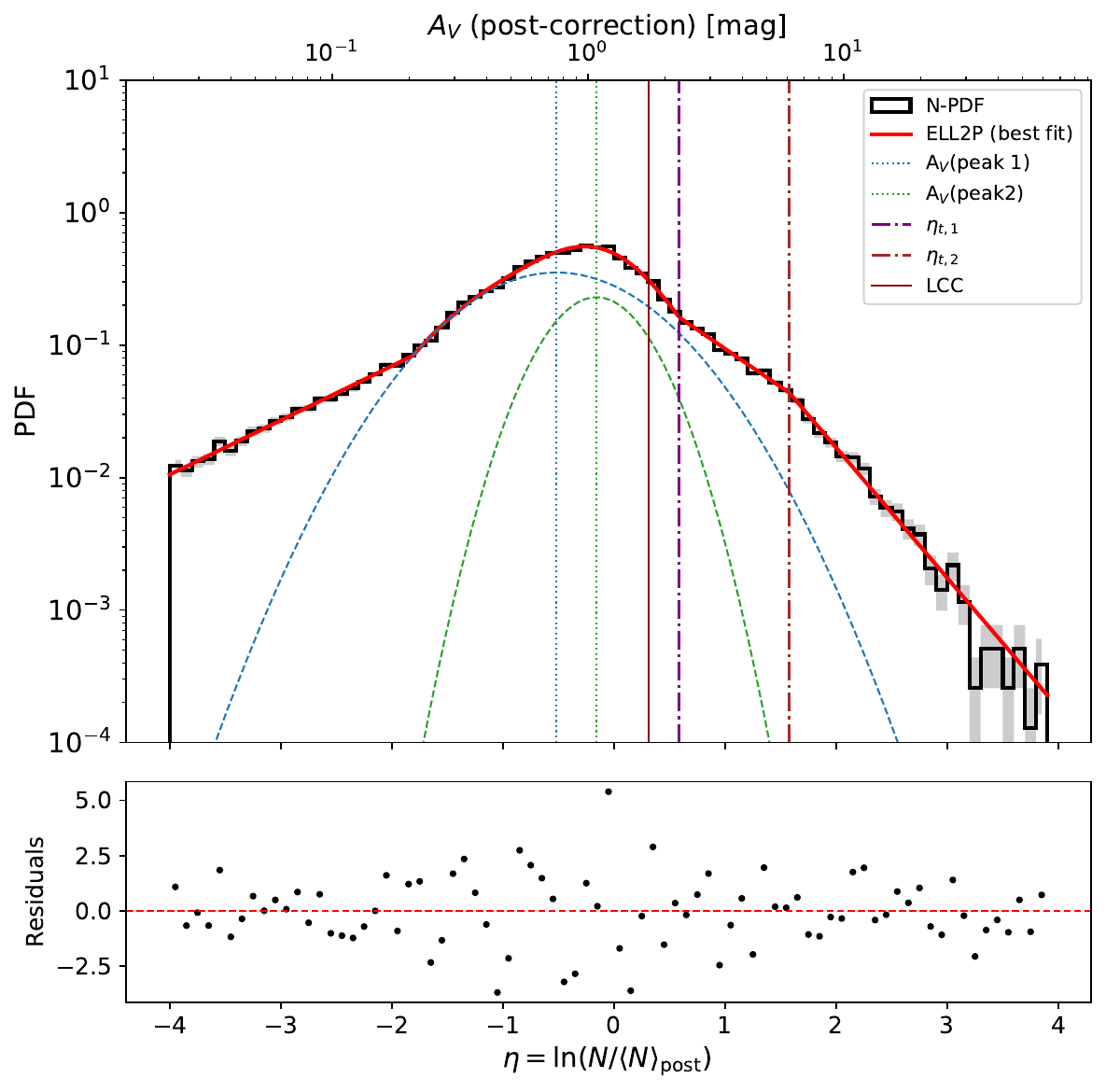}
    \caption{Example of a fitted N-PDF through the MCMC routine, which in this case was best fit by the ELL2P model. The black histogram indicates the N-PDF of a MIRION cutout, while the overlaid red line is the resulting MCMC fit. The black shaded region at high $\eta$ indicates Poisson errors for the N-PDF. See text for details.}
    \label{fig:NPDF_placeholder}
\end{figure}

To fit the N-PDFs, an initial guess of each model parameter is obtained using a \textsc{scipy} curve fit. The resulting parameters are fed into a Markov Chain Monte Carlo (MCMC) fitting routine from the Python library \textsc{emcee}, which then provides the best-fitting parameters. This routine uses 50 walkers with 30,000 steps each, which shows convergence by an average Potential Scale Reduction Factor ($\hat{R}$) < 1.05 and visual inspection of trace plots. This was repeated for all eight model combinations, and the model with the lowest BIC was adopted. A summary of the best-fitting model and model parameters for the candidate intermediate-mass and high-mass MIRION objects are shown in Table~\ref{tab:BIC_model_results}, while an example fit is shown in Fig.~\ref{fig:NPDF_placeholder}.

Parameters derived from sources with significant unrelated emission, identified through visual inspection, are flagged as being less reliable.

\subsection{Star-Formation Rate Calculation}\label{sec:SFR_Calc}

Star-formation rates (SFRs) associated with each MIRION source studied were calculated through young stellar object (YSO) counting using information from the \citet{Winston2019} SMOG YSO catalogue. Two different techniques were used. In one case we followed \citet{Lada2010} in which the SFR is given by 
\begin{equation}
{\rm SFR} = 0.25N_{\rm YSO} \times 10^{-6}~{\rm M}_\odot {\rm yr}^{-1},
\end{equation}
where $N_{\rm YSO}$ in our case includes only Class I and Class II YSOs, as Class III YSOs require additional information to be differentiated from main-sequence stars \citep{Lada1987}. A similar method from \citet{Dib2025} determines the SFR using counts of individual YSO classes within a region,
\begin{equation}
{\rm SFR}_i = N_i\frac{\left<M\right>}{\tau_i},
\end{equation}
where the index $i$ represents the different YSO classes, $\left<M\right>$ is the mean total protostellar mass (0.5 M$_\odot$), and $\tau_i$ is the typical lifetime of the YSO class. \citet{Dib2025} simulations suggest that using YSO counts for the earliest class results in the most accurate SFR estimates, so we used class I YSO counts and $\tau\sim0.44$~Myr from \citet{Evans2009}. We found that, in general, both techniques gave similar results, so we adopted the average value as the SFR. 

\section{Results and Discussion}\label{sec:Results}

\subsection{N-PDF Properties} \label{sec:NPDF_Props}

As summarized in Table~\ref{tab:BIC_model_results}, $\sim$85 per cent of high-mass sources were best fit by the ELL2P model, and $\sim$15 per cent by the LLP and ELLP models. Conversely, only $\sim$43 per cent of the candidate intermediate-mass sources were best fit by the ELL2P models, $\sim$29 per cent by ELLP, $\sim$17 per cent by ELP, $\sim$7 per cent by EL2P, and only one model each by LL2P and LLP. While most high-mass models were best fit with a second power-law tail, only half of the candidate intermediate-mass sources had a second power-law tail. 

\begin{figure}
    \centering
    \includegraphics[width=1.0\linewidth]{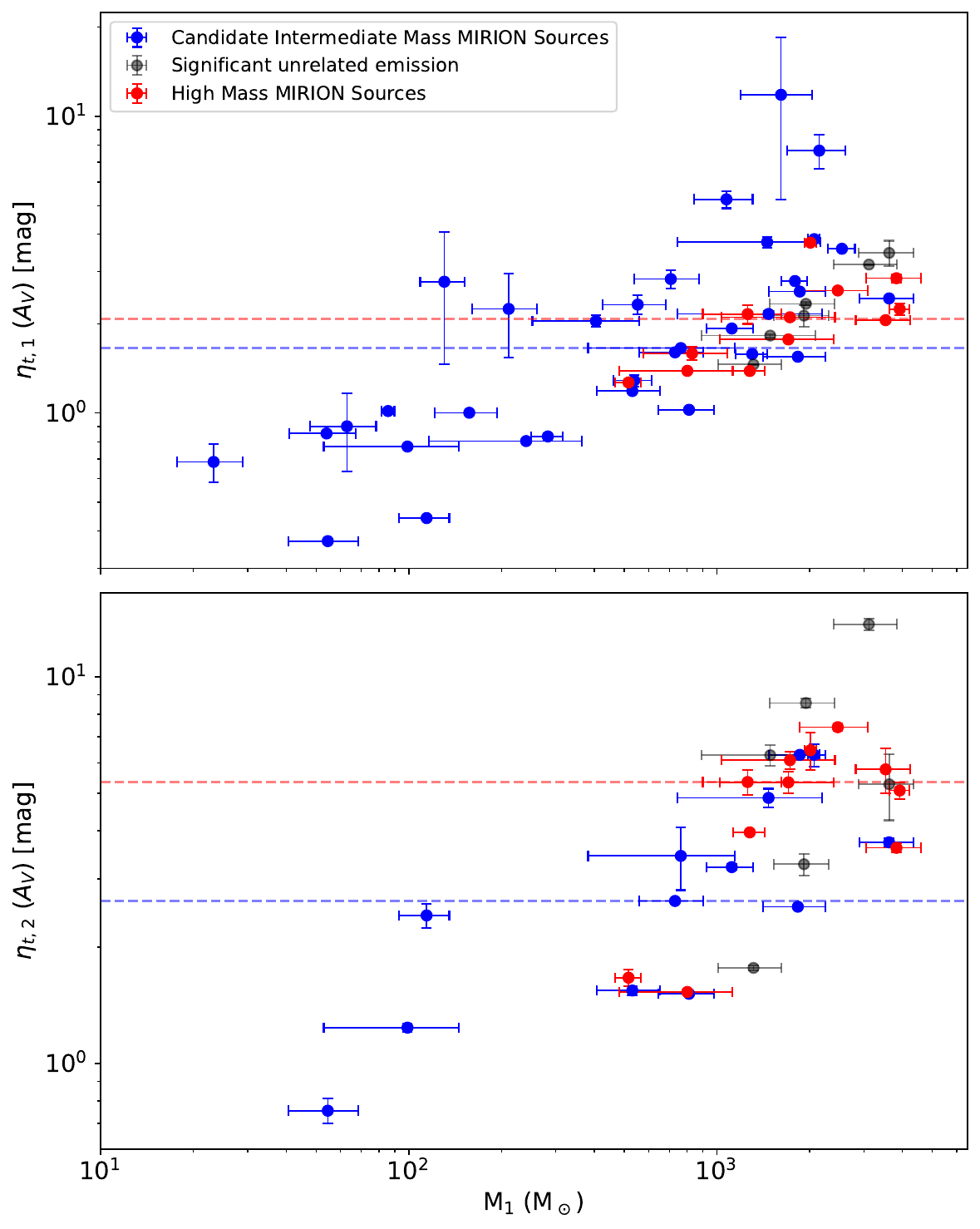}
    \caption{Transitional column densities for the first (top) and second (bottom) deviation points ($\eta_t$) versus the total gas mass for all material above $A_V=1$ mag ($M_1$). Blue points are candidate intermediate-mass MIRION sources, red points are high-mass MIRION sources, and grey points are low-reliability MIRION sources. The blue and red dashed, horizontal lines mark the median $\eta_t$ for the intermediate- and high-mass samples respectively. The y-axis is log-scaled for better visibility. See text for details.}
    \label{fig:eta_t}
\end{figure}

Shown in Fig.~\ref{fig:eta_t} are the best-fitting $\eta_{t,1}$($A_V$) and $\eta_{t,2}$($A_V$) as a function of the total gas mass for each region. Three sources, 3228, 3246, and 3264 are not included in the plots as they have negligible total gas mass (post-correction) above $A_V=1$. $\eta_t$ is expressed in terms of $V$-band extinction using $A_V = N_{\text{H}_2}/0.94\times10^{21}$, with $\left[N_{\text{H}_2}\right] = {\rm cm}^{-2}$ and the conversion factor having units of cm$^{-2}$ mag$^{-1}$. The total gas mass is calculated from $M_1 \propto AN_{H_2} \mu m_H$, where $A$ is the pixel area in pc$^2$, calculated using the distance to each object and the pixel size of the column density map, $\mu\textsubscript{H}=2.8$ is the mean molecular weight, $m\textsubscript{H}=1.67\times10^{-24}$~g is the hydrogen mass, and N$\textsubscript{$H_2$}$ is the column density above an $A_V=1$, adopted for consistency with S22. A unit conversion factor is applied to obtain the total gas mass in solar units M$_\odot$. Regions that had significant, likely unrelated, emission near the borders of the cutout were identified as low-reliability sources and are represented as grey points. The uncertainties in the parameters are obtained from the distributions in each MCMC fit, and the mass uncertainties are propagated from the distance uncertainties given in \citet{Devine2026}.

The deviation points of the first and second power-law tails are seen to follow similar trends with total gas mass as those identified in S22. Our objects cover similar $\eta_t$ and mass ranges to the low- and intermediate-mass classifications in their work, however it is important to note the difference in naming conventions: S22 defines `intermediate-mass' star-forming regions as those with masses typically between $10^4-10^5$ M$_\odot$ that form mainly low- and intermediate-mass stars, but also some high-mass stars, and `low-mass' star-forming regions as those with masses between $10^3-10^4$ M$_\odot$ that typically form low-mass stars. Adopting these classifications, all of our sources would be classified as either `low-mass' or `intermediate-mass', despite the presence of high-mass star-forming tracers in our high-mass sample.

\begin{figure}
    \centering
    \includegraphics[width=1.0\linewidth]{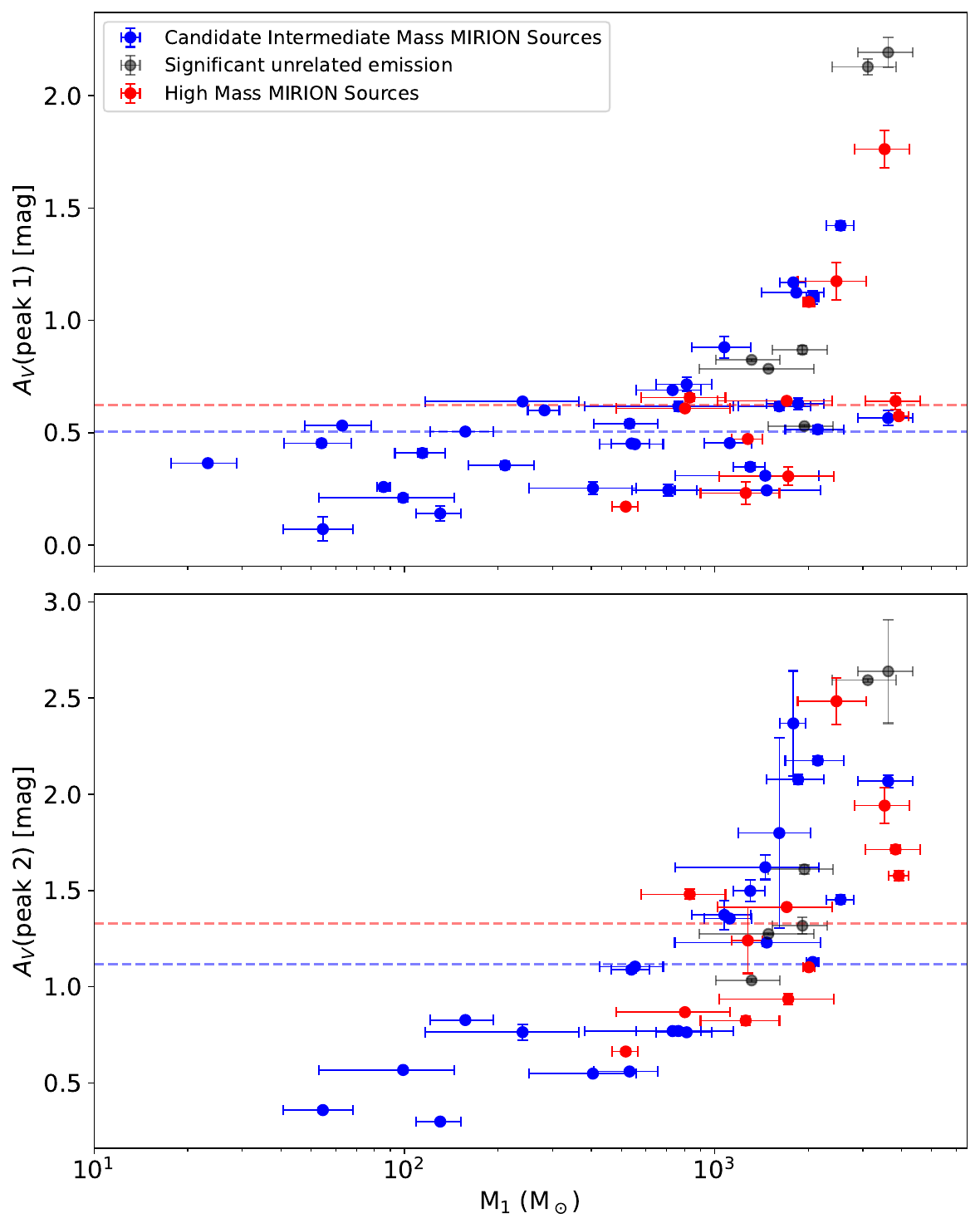}
    \caption{As in Fig.~\ref{fig:eta_t}, but plotting the first and second log-normal peak of the N-PDF (in $A_V$) versus $M_1$.}
    \label{fig:Avpeak}
\end{figure}

Fig.~\ref{fig:Avpeak} shows $A_V(\text{peak 1})$ and $A_V(\text{peak 2})$ versus $M_1$, again showing similar trends as seen in S22. Some of the higher-mass sources in our study have peak $A_V$ values larger than those reported by S22 for regions of similar mass. This is likely due to the fact that their cutout sizes vary widely in scale, with some exceeding $\sim$3000 pc$^2$, while in our study all cutout scales are bound to 100 pc$^2$. To test this we increased the cutout size to 400 pc$^2$ and 900 pc$^2$ for two of the highest-mass sources in our sample, MIRION 3213 and MIRION 3263. For MIRION 3213 peak $A_V\text{(peak 1)}$ dropped by 1.09 and 1.37 mag for the 400 and 900 pc$^2$ cutout scales respectively. Similarly, the MIRION 3263 peak $A_V$  dropped by 0.41 and 0.56 mag. These shifted values are closer to those seen in S22 regions with similar $M_1$. However, as discussed earlier, for our set of sources the use of larger cutouts is generally not desirable as it leads to the inclusion of unrelated emission.

Based on Figs.~\ref{fig:eta_t} and ~\ref{fig:Avpeak}, we separated the CIM MIRION sources into two subsets based on whether or not the CIM sources overlapped with HM sources. This is based on the $\eta_{t,1}$ and $A_V(\text{peak 1})$ parameters, as not all sources were best fit by a second log-normal or power-law component. In both Fig.~\ref{fig:eta_t} and Fig.~\ref{fig:Avpeak} the non-overlapping sources are found beneath $\sim$500 M$_\odot$ for $\eta_{t,1}$ and $A_V(\text{peak 1})$. We refer to the 13 non-overlapping sources as the lower-mass CIM sources or CIM$_\text{low}$, and the remaining higher-mass CIM sources as CIM$_\text{high}$. While some of the CIM and HM regions share essentially the same mass reservoir because they are close to one another, most of the overlap seen in Fig.~\ref{fig:eta_t} involves widely separated regions with different mass reservoirs. Interestingly, most of the CIM$_\text{low}$ sources were best fit by simpler models (9 with one power-law tail, 4 with two), whereas the CIM$_\text{high}$ sources were dominated by the more complex models (16 with two power-law tails, 10 with one), which may reflect intrinsic differences in their local environments.

\begin{figure}
    \centering
    \includegraphics[width=1.0\linewidth]{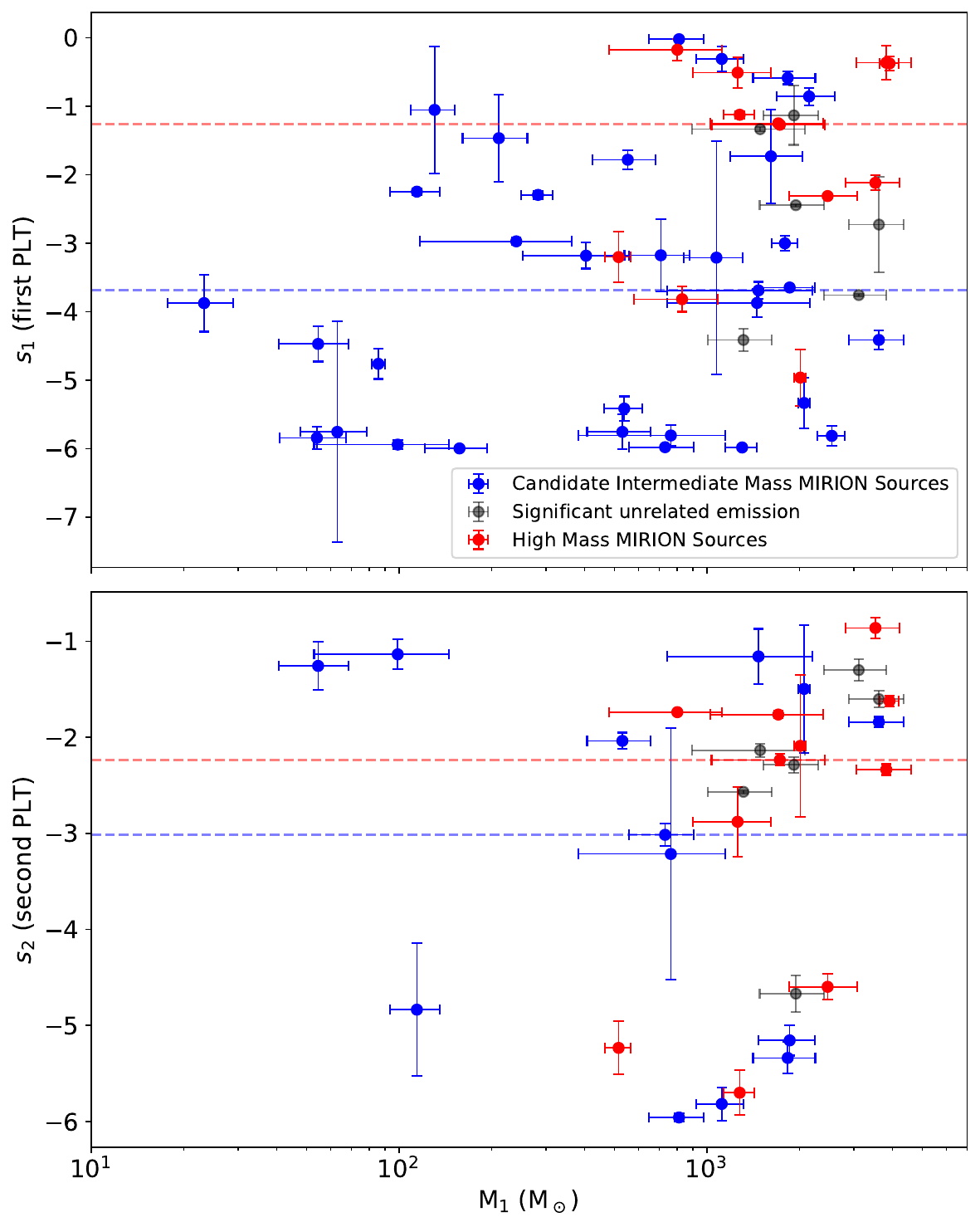}
    \caption{Same as in Fig.~\ref{fig:eta_t}, but plotting the first and second power-law slopes of the N-PDF versus $M_1$.}
    \label{fig:PLSlopes}
\end{figure}

The first and second power-law slopes seen in Fig.~\ref{fig:PLSlopes} exhibit significant spread, where some sources fall outside of the expected range (between 4 and 1) as discussed in Section~\ref{sec:NPDFs}. Through inspection of the column density maps and N-PDFs, many of these regions with excessively steep slopes have little dense gas mass, few pixels or very little contrast, where the amount of material past the N-PDF peak drop off rapidly. By forcing models with power-law slopes (justified from the consideration of the star-forming nature of the central MIRION objects), some slopes clustered around the minimum of 6 set as a prior in the MCMC fitting routine, and could be better fit by models which exclude power-law tails such as the ELL model used for Draco in S22. Regardless, when excluding sources with excessively steep slopes, the overall trends between the candidate intermediate-mass, high-mass, CIM$_\text{low}$ and CIM$_\text{high}$ sources remain unchanged, with only four CIM$_\text{low}$ sources being removed.

As discussed in detail in S22, the power-law tails of N-PDFs can arise from both small-scale core collapse as well as larger scale accretion from striations and sub-filaments. These slopes are generally steeper for less evolved star-forming regions, which flatten out over time and have been shown to correlate with the class 0 YSO fractions (see \citealt{Stutz2015, AbreuVicente2015}). The second power-law slope can be either flatter or steeper than the first, where a flatter second power-law slope may arise from stellar feedback, increasing star-formation efficiency, thermodynamic effects, or small-scale convergent flows. The steeper second power-law slope may arise from processes such as concealment due to resolution limitations or magnetic field orientation.

The N-PDF widths of the log-normal components for both the CIM and HM samples exhibit similar spread for sources over a similar mass range seen in S22. For the HM sources, $\sigma_{\eta,2}$ are on average more broad than $\sigma_{\eta,1}$. While this width can be attributed to the sonic Mach number of the gas in an isothermal cloud \citep{Chen2018}, the shape of the N-PDF at low column-densities is highly sensitive to map area size and background subtraction, and generally lies beneath the sensitivity limit at the last-closed contour.

In summary, our sample of MIRION environments shares properties similar to the `low-' and `intermediate-mass' star-forming regions studied in S22. We have recovered trends in $\eta_t$ and $A_V\text{(peak)}$ versus the total gas mass. The log-normal widths cover a similar range, and a majority of the power-law slopes fall within the accepted range of 4 to 1. We identified an isolated subset of CIM sources beneath $\sim$500 M$_\odot$ (see Fig.~\ref{fig:eta_t} and Fig.~\ref{fig:Avpeak}). The majority of these objects also have $\eta_{t,1}$ and $A_V\text{(peak 1)}$ values beneath those seen in the HM sample. We speculate that that the CIM$_\text{low}$ sample are true intermediate-mass star-forming sites which lack sufficient material to eventually form massive stars. In contrast the CIM$_\text{high}$ sample share similar environmental properties to the HM sample and thus could go on to form high-mass stars.

\subsection{Star-Formation Rates} \label{sec:SFR}

\begin{figure}
    \centering
    \includegraphics[width=1.0\linewidth]{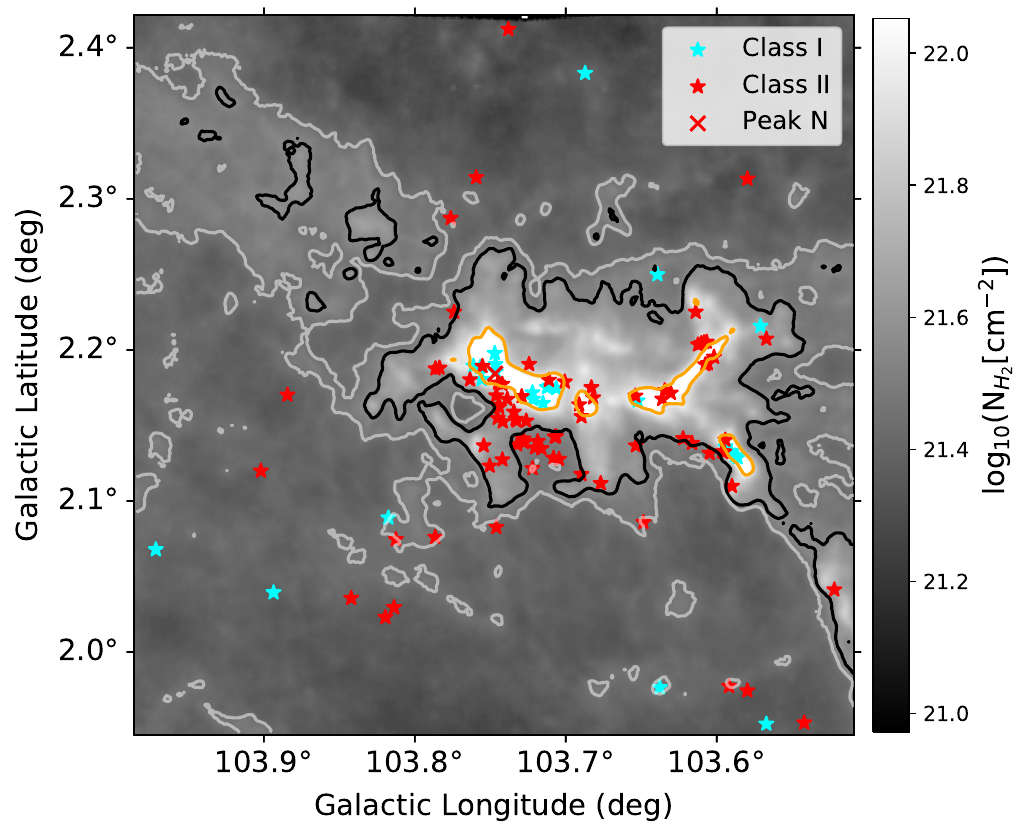}
    \caption{Example greyscale column density map of MIRION 3106 showing the Class I (cyan) and II (red) YSOs with contours at the last-closed contour (black), the $M_1$ total gas contour (white) as well as the $A_V=8$ mag dense gas contour (orange).}
    \label{fig:YSO_CDM_placeholder}
\end{figure}

\begin{figure}
    \centering
    \includegraphics[width=1.0\linewidth, alt={The alt-text you wish to include.}]{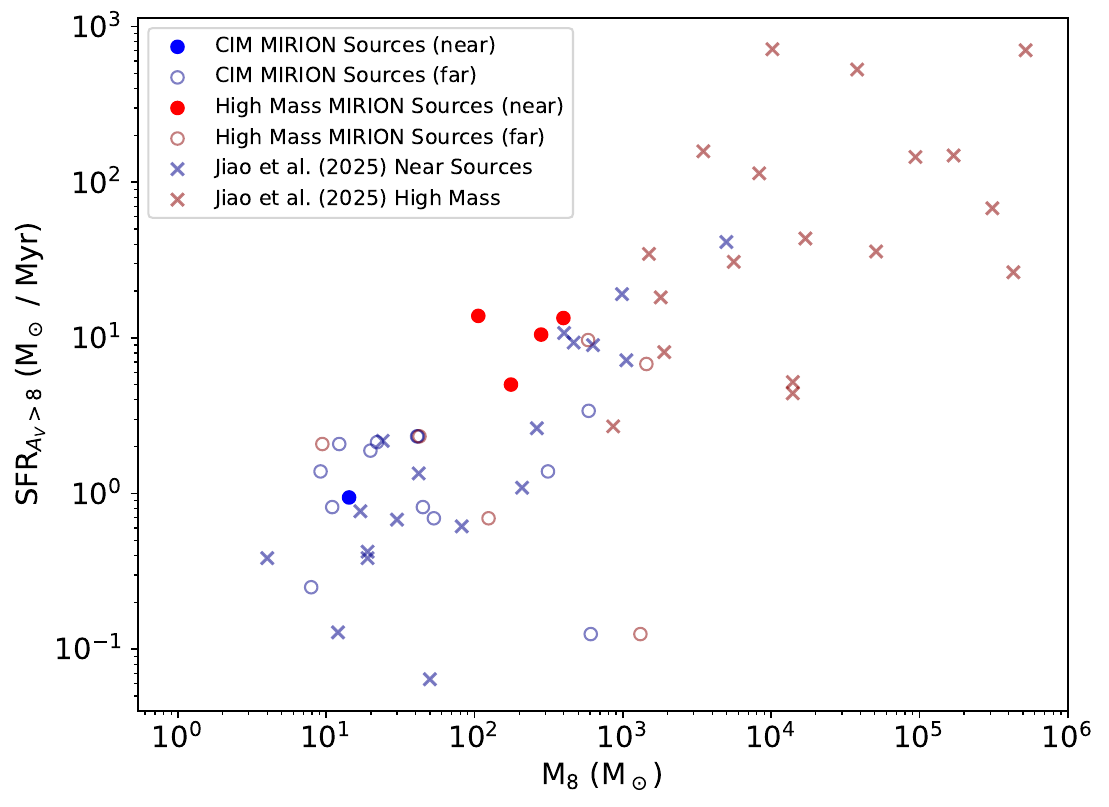}
    \caption{SFRs estimated through YSO counting. The filled blue circles indicate candidate intermediate-mass sources within 2 kpc, while the unfilled blue circles indicate those further than 2 kpc. Similarly, the filled red circles indicate high-mass sources within 2 kpc, while the unfilled red circles indicate those further than 2 kpc. The red and blue crosses represent the data from \citet{Jiao2025} for reference. See text for details.}
    \label{fig:SFR}
\end{figure}

\citet{Jiao2025} found that higher-mass star-forming regions had more dense gas mass and larger SFRs than those classified as nearby, which were predominantly lower-mass star-forming regions (Orion being one notable exception for example). The MIRION objects in our study cover a similar range in parameter space to their lower-mass sources, and we find a similar correlation between SFR and dense gas mass. This is illustrated in Fig.~\ref{fig:SFR} in which we plot data from \cite{Jiao2025} along with our data. The SFR is calculated as described in Section~\ref{sec:SFR_Calc} and is plotted against the dense gas mass, i.e. the total mass (calculated post-background correction) above $A_V = 8$ mag. For each source the SFR was calculated using counts of YSOs found only within the $A_V>8$ mag (dense gas) contour. While 10 of the 13 HM sources had dense gas above $A_V>8$ mag, only 16 of the CIM sources contained any dense gas. We note that while many of the sources lack dense gas, all but one source had at least one class I or II YSO within the cutout region, as can be seen in Fig.~\ref{fig:YSO_CDM_placeholder}. Our SFR measured in this way may be an underestimate by excluding YSOs outside of the dense gas contour; however including all YSOs within the field could overestimate the SFR by including unrelated foreground or background YSOs. Regardless, we see that there is a positive correlation between SFR and dense gas mass, and that our HM sample has a larger SFR and dense gas mass than the CIM sample (see Table~\ref{tab:sfr_dgm}).

Since our YSO counting technique suffers from crowding and completeness issues at larger distances, we have isolated a subset of MIRION sources found at distances less than 2 kpc (shown as ``x" in Fig~\ref{fig:SFR}). Looking only at this near subset, we see that the correlation between SFR and dense gas mass remains, and there is also a similar ranking of the HM and CIM median values as seen with the full sample (see Table~\ref{tab:sfr_dgm}).

\begin{table}
\centering
\caption[SFR DGM Results]{Median SFR (calculated within the $A_V>8$ mag contour) and dense gas mass for various subsets of MIRION sources. Note this only includes sources having non-zero dense gas mass}
\label{tab:sfr_dgm}
\begin{tabular}{lccc}
\hline
Subset & $N_{A_V>8}$ & Median SFR$_{A_V>8}$ & Median $M_{A_V>8}$ \\
 & & (M$_\odot$ Myr$^{-1}$) & (M$_\odot$) \\
\hline
HM & 10 & 5.9 & 229 \\
IM & 16 & 1.2 & 20.9 \\
HM$_\text{near}$ & 4 & 12.0 & 229 \\
CIM$_\text{near}$ & 1 & 0.9 & 14.3 \\
CIM$_\text{high}$ & 12 & 1.6 & 41.2 \\
CIM$_\text{low}$ & 4 & 0.1 & 7.2 \\
\hline
\end{tabular}
\end{table}

\section{Conclusion}\label{sec:Conclusion}
In this paper, we investigated the environments around candidate intermediate-mass and high-mass star-forming regions from the SMOG area of the outer Galaxy.  This was accomplished through the creation of mosaicked column density maps, assembled from both \textit{Herschel} PACS HPDP and SPIRE cutouts at 250, 350 and 500 $\mu$m bands. This resulted in a 30 degree$^2$ column density map of the SMOG region, where 10$\times$10 pc cutouts around each MIRION source were obtained. For each cutout, eight different fits comprised of error slopes, log-normals and power-laws provided N-PDF parameters such as the peak column densities, transitional column densities, power-law slopes and log-normal widths, where the model with the lowest BIC score was adopted. The total gas mass ($M_1$) and dense gas mass ($M_8$) of each cutout was additionally obtained. 

The trends seen in this work are consistent with those seen in previous studies, which show an increasing $\eta_{t,1}$, $\eta_{t,2}$, $A_V\text{(peak 1)}$ and $A_V\text{(peak 2)}$ with $M_1$. While a large fraction of the intermediate-mass sources (CIM$_\text{high}$) occupied the same locus of points seen for the high-mass sample, a subset of these sources (CIM$_\text{low}$) were found at lower values of $\eta_t$, $A_V$, and $M_1$. Estimates of the star-formation rates were also obtained. In general, the sources associated with high-mass star formation had larger SFRs and dense gas masses than a majority of the intermediate-mass star-forming regions.

Provided that the CIM$_\text{low}$ sources are true photodissociation regions as suggested by their infrared colours, their low gas-masses and N-PDF properties increase the likelihood that they are true intermediate-mass star-forming sites, lacking sufficient material to eventually form massive stars. 

We conclude that the investigation of environmental conditions around young star-forming sites as presented in this study is a promising technique to predict their future evolution without the necessity of targeted follow-up observations.

\section*{Acknowledgements}
Partial support for this research was provided by the National Science Foundation (NSF) grant no. 2307806. This research has made use of the NASA/IPAC Infrared Science Archive, which is funded by the National Aeronautics and Space Administration and operated by the California Institute of Technology. We thank all Milky Way Project volunteers for their work in identifying MIRION objects.

\section*{Data Availability}
The majority of the \textit{Herschel} data underlying this article were accessed from the NASA/IPAC Infrared Science Archive (http://irsa.ipac.caltech.edu/). In addition, this study is based on observations obtained with \textit{Planck} (http://www.esa.int/Planck), an ESA science mission with instruments and contributions directly funded by ESA Member States, NASA, and Canada. The derived data generated in this research will be shared on reasonable request to the corresponding author. 

\bibliographystyle{mnras}
\bibliography{bib}

\appendix

\section{Associated Clump Properties}
\label{appendix:clumps}

\begin{figure*}
    \centering
    \includegraphics[width=1.0\linewidth]{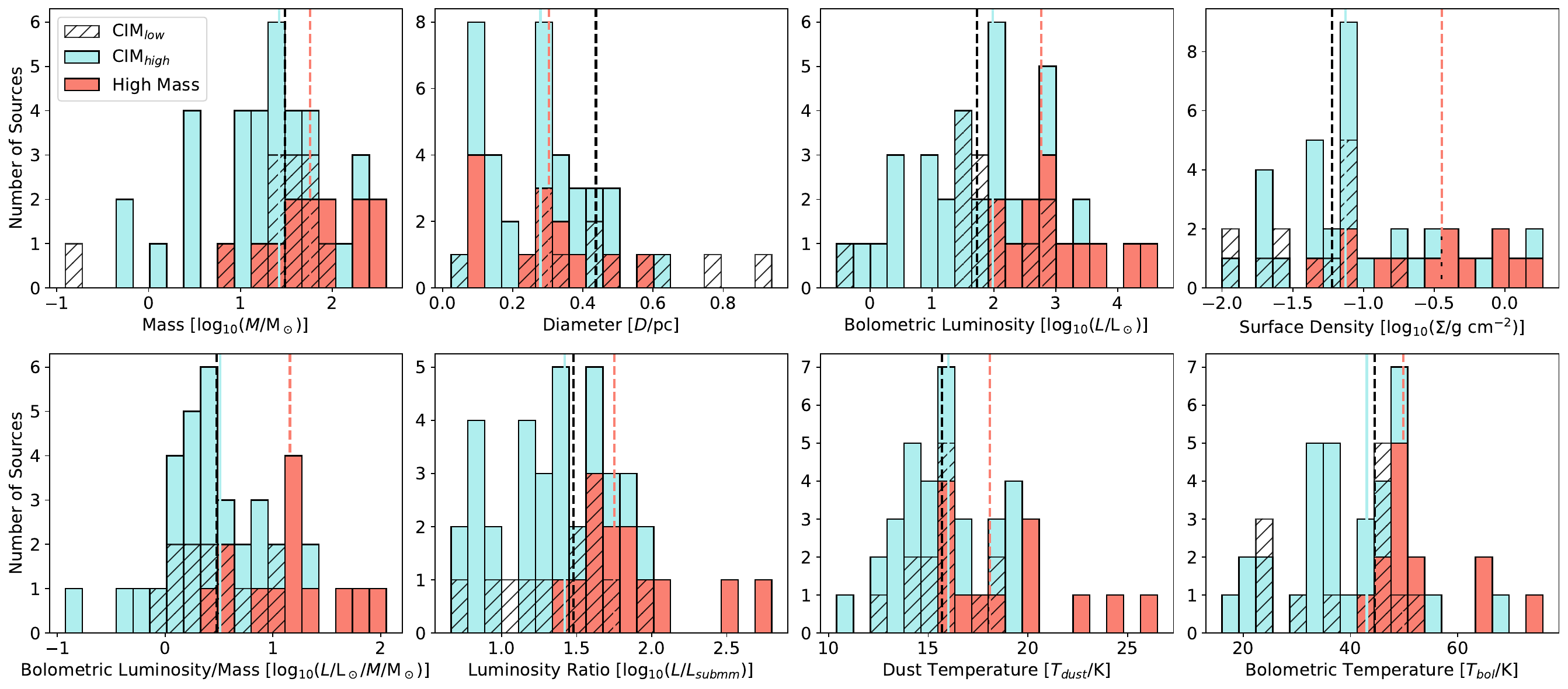}
    \caption{Physical properties of Hi-GAL matched MIRION catalogue sources in the SMOG region. The first three histograms show distance dependent physical properties that have been re-scaled using the new distances from \citet{Devine2026}, while the remainder are distance independent. Vertical lines indicate the median for each quantity.}
    \label{fig:PhysPropHist}
\end{figure*}

In this section we investigate the \textit{Herschel} clumps associated with each MIRION source  found in the HM,  CIM$_\text{high}$, and CIM$_\text{low}$ subsets using data from \citet{Devine2026}. Fig.~\ref{fig:PhysPropHist} shows the distributions for both distant dependent properties (mass, diameter, bolometric luminosity) and distance independent properties (bolometric to submillimetre luminosity ratio, luminosity to mass ratio, surface density, dust temperature, and bolometric temperature). 

Unsurprisingly, the distributions for the CIM$_\text{low}$ and CIM$_\text{high}$ sources overlap substantially, with the median values being roughly equal in most cases. The high-mass sample shows elevated values for most of the physical properties, reflecting trends commonly seen in the literature \citep{Motte2018}. The distinction between the CIM$_\text{low}$ and CIM$_\text{high}$ subsets only becomes apparent when investigating their large-scale environments. 

\section{Background Column Densities}
\label{appendix:Background_ColumnDensities}
Listed in Tables~\ref{tab:BackgroundNH2_HM} and \ref{tab:BackgroundNH2_IM} are the cutout sizes, distances and mean background column densities for the environments around the intermediate-mass and high-mass MIRION objects as discussed in Section~\ref{sec:NPDF_Const}.

\begin{table}
\centering
\caption[Background Column Densities for High-Mass Sources]{Background Column Densities for High-Mass Sources. Size is the 10$\times$10 parsec cutout area at the distance of each MIRION object.}
\label{tab:BackgroundNH2_HM}
\begin{tabular}{lccccc}
\hline\hline
MIRION ID & $l$ & $b$ & Size & Distance & $\log_{10}N_{\mathrm{H}_2}$ \\
& deg & deg & arcminute & pc & cm$^{-2}$ \\ 
\hline
3094 & 103.483 & 2.000 & 28.65 & 1200 & 21.304 \\
3100 & 103.639 & 1.088 & 11.05 & 3110 & 21.399 \\
3102 & 103.689 & 0.436 & 5.97 & 5760 & 21.444 \\
3106 & 103.748 & 2.182 & 28.65 & 1200 & 21.287 \\
3111 & 103.874 & 1.859 & 28.65 & 1200 & 21.281 \\
3112 & 103.955 & 1.098 & 6.14 & 5600 & 21.452 \\
3133 & 104.351 & 0.403 & 10.68 & 3220 & 21.384 \\
3154 & 104.725 & 0.442 & 5.46 & 6300 & 21.413 \\
3184 & 105.627 & 0.340 & 9.07 & 3790 & 21.435 \\
3198 & 105.963 & 0.419 & 11.02 & 3120 & 21.330 \\
3213 & 106.498 & 0.925 & 42.97 & 800 & 21.372 \\
3263 & 108.197 & 0.580 & 7.81 & 4400 & 21.437 \\
3281 & 108.781 & 0.252 & 11.98 & 2870 & 21.576 \\
\hline
\end{tabular}
\end{table}

\begin{table*}
\centering
\caption[Background Column Densities for CIM Sources.]{Background Column Densities for CIM Sources. Size is the same as in \autoref{tab:BackgroundNH2_HM}.}
\label{tab:BackgroundNH2_IM}
\begin{tabular}{lccccc}
\hline\hline
MIRION ID & $l$ & $b$ & Size & Distance & $\log_{10}N_{\mathrm{H}_2}$ \\
& deg & deg & arcminute & pc & cm$^{-2}$ \\ 
\hline
3069 & 102.822 & 1.191 & 11.42 & 3010 & 21.288 \\
3074 & 103.224 & 0.676 & 46.46 & 740 & 21.272 \\
3086 & 103.462 & 1.444 & 11.90 & 2890 & 21.420 \\
3091 & 103.471 & 1.544 & 5.43 & 6330 & 21.305 \\
3092 & 103.479 & 1.519 & 5.50 & 6250 & 21.285 \\
3096 & 103.518 & 1.527 & 5.43 & 6330 & 21.288 \\
3105 & 103.727 & 1.805 & 5.89 & 5840 & 21.264 \\
3109 & 103.802 & 0.408 & 5.64 & 6100 & 21.423 \\
3114 & 104.011 & 1.267 & 11.13 & 3090 & 21.392 \\
3115 & 104.055 & 0.998 & 11.13 & 3090 & 21.457 \\
3118 & 104.136 & 1.278 & 11.05 & 3110 & 21.463 \\
3135 & 104.356 & 0.414 & 10.68 & 3220 & 21.394 \\
3139 & 104.405 & 0.365 & 11.05 & 3110 & 21.371 \\
3141 & 104.424 & 1.180 & 12.50 & 2750 & 21.410 \\
3149 & 104.670 & 1.242 & 28.65 & 1200 & 21.312 \\
3156 & 104.744 & 0.546 & 5.25 & 6550 & 21.399 \\
3177 & 105.503 & 0.624 & 44.65 & 770 & 21.307 \\
3185 & 105.669 & 1.656 & 12.83 & 2680 & 21.428 \\
3187 & 105.718 & 1.761 & 13.02 & 2640 & 21.413 \\
3189 & 105.744 & 1.807 & 5.17 & 6650 & 21.426 \\
3191 & 105.757 & 0.333 & 10.95 & 3140 & 21.369 \\
3194 & 105.836 & 0.327 & 11.50 & 2990 & 21.345 \\
3197 & 105.954 & 0.487 & 10.95 & 3140 & 21.354 \\
3203 & 106.073 & 0.365 & 11.73 & 2930 & 21.302 \\
3208 & 106.258 & 0.941 & 12.28 & 2800 & 21.411 \\
3217 & 106.675 & 1.896 & 12.88 & 2670 & 21.267 \\
3218 & 106.683 & 1.892 & 12.88 & 2670 & 21.272 \\
3221 & 106.741 & 1.325 & 45.23 & 760 & 21.378 \\
3225 & 106.918 & 0.613 & 9.85 & 3490 & 21.410 \\
3228 & 107.091 & 2.186 & 42.44 & 810 & 21.247 \\
3239 & 107.543 & 1.817 & 43.52 & 790 & 21.255 \\
3244 & 107.682 & 1.194 & 45.23 & 760 & 21.294 \\
3246 & 107.689 & 0.236 & 11.81 & 2910 & 21.391 \\
3262 & 108.181 & 0.611 & 11.90 & 2890 & 21.360 \\
3264 & 108.213 & 0.141 & 11.85 & 2900 & 21.414 \\
3266 & 108.368 & 0.630 & 44.07 & 780 & 21.324 \\
3271 & 108.580 & 0.692 & 12.02 & 2860 & 21.502 \\
3273 & 108.596 & 0.495 & 13.75 & 2500 & 21.545 \\
3275 & 108.691 & 0.275 & 11.98 & 2870 & 21.633 \\
3277 & 108.737 & 2.044 & 5.36 & 6410 & 21.299 \\
3279 & 108.762 & 0.461 & 11.98 & 2870 & 21.530 \\
3285 & 108.990 & 1.513 & 44.65 & 770 & 21.216 \\
\hline
\end{tabular}
\end{table*}

\bsp	
\label{lastpage}
\end{document}